\documentclass[default,trackchanges]{aastex701}

\begin{document}

\title{Mapping the Gaia DR4 Black Hole Candidates with LAMOST Spectroscopic Observations}

\author[0000-0002-7135-6632]{Senyu Qi}
\affiliation{Department of Physics, Tsinghua University, Haidian District, Beijing 100084, China}
\email[show]{qisenyu@mail.tsinghua.edu.cn} 

\author[orcid=0000-0002-7334-2357]{Xiaofeng Wang}
\affiliation{Department of Physics, Tsinghua University, Haidian District, Beijing 100084, China}
\email[show]{wang\_xf@mail.tsinghua.edu.cn}

\author[0000-0002-5839-6744]{Tuan Yi}
\affiliation{Independent Researcher}
\email[]{.edu}

\author[0000-0003-3137-1851]{Wei-min Gu}
\affiliation{Department of Astronomy, Xiamen University, Xiamen, Fujian 361005, China}
\email[]{guwm@xmu.edu.cn}

\author[0000-0002-2419-6875]{Zhi-xiang Zhang}
\affiliation{College of Physics and Information Engineering, Quanzhou Normal University, Quanzhou, Fujian 362000, China}
\email[]{.edu}

\begin{abstract}
We cross-match the 126 dormant black hole candidates in the Gaia DR4 \texttt{gaiadr4.bh\_two\_body\_orbit} catalog with LAMOST low- and medium-resolution spectroscopy, and identify spectroscopic observations for four systems with \texttt{confidence\_level = 1} or \texttt{2}: Gaia BHOI-027, Gaia BH6, Gaia BHOI-037, and Gaia BHOI-059. 
Among them, Gaia BHOI-027 is found to have a radial velocity variation (RV) of only $\sim 30\,\mathrm{km\,s^{-1}}$, within five LAMOST epochs spanning from 2017 to 2026. This range is inconsistent with the published Gaia DR4 orbit ($e = 0.9895$, $K_1 = 260.2\,\mathrm{km\,s^{-1}}$).
A joint fit to the Gaia along-scan astrometry and LAMOST barycentric RVs yields a lower-amplitude orbit ($P \simeq 420.1\,\mathrm{d}$, $e \simeq 0.725$, $a_0 \simeq 0.389\,\mathrm{mas}$, $K_1 \simeq 15.9\,\mathrm{km\,s^{-1}}$). 
Assuming a dark companion, the fit gives $M_2 \approx 0.50\,M_\odot$, which such a low mass disfavors a black hole companion.
For Gaia BH6, a joint fit to the LAMOST spectrum and multiband photometry gives $T_{\mathrm{eff}} \simeq 43,100\,\mathrm{K}$, $\log g \simeq 5.65$, and $R \simeq 0.120\,R_\odot$. These parameters, together with the presence of \ion{He}{2} absorption in the spectra, favor the classification of the visible star as a hot subdwarf. 
For Gaia BHOI-037 and Gaia BHOI-059, the single-epoch LAMOST RVs, measured at their observed phases, agree with the published Gaia DR4 \texttt{AstroSpectroSB1} orbit and the HERMES-calibrated Gaia astrometric orbit, respectively.
\end{abstract}


\section{Introduction}
\label{sec:intro}

Stellar-mass black holes (BHs) are the end products of massive stars and provide essential constraints on stellar evolution, core-collapse supernova mechanisms, natal kicks, and binary interactions \citep{2003MNRAS.341..385P,2017NewAR..78....1M}. 
The vast majority of confirmed stellar-mass BHs have been discovered in X-ray binaries through high-energy emission powered by accretion from a companion star \citep{2006ARA&A..44...49R,2016A&A...587A..61C}. Optical spectroscopy and gravitational microlensing have revealed a few non-accreting systems  \citep{2018MNRAS.475L..15G,2022NatAs...6.1085S,2022ApJ...933...83S}.
Because X-ray binaries are strongly biased toward short-period, interacting systems, the much larger predicted population of detached, dormant BH binaries in the Milky Way remained largely hidden \citep{2017MNRAS.470.2611M,2022ApJ...931..107C}. 
The Gaia mission has transformed this landscape by measuring high-precision astrometric wobbles of luminous companion stars across the sky. 
Combined with ground-based radial velocity (RV) follow-up, Gaia DR3 and pre-release DR4 data enabled the confirmation of the landmark dormant BH binaries Gaia~BH1, Gaia~BH2, and Gaia~BH3 \citep{2023MNRAS.518.1057E,2023MNRAS.521.4323E,2024A&A...686L...2G}.
Gaia astrometry and wide-field spectroscopic surveys such as the Large Sky Area Multi-Object Fiber Spectroscopic Telescope (LAMOST) have also identified samples of binaries with white dwarf, neutron star, and mass-gap compact-object companions \citep{2024MNRAS.529.3729S,2024OJAp....7E..58E,2024NatAs...8.1583W,2026ApJ..1010..216Z,2026arXiv261114998Z}.

Relative to DR3, the DR4 data roughly double both the temporal baseline (to $\sim 5.5\,\mathrm{yr}$) and the number of observations, while improving the non-single-star (NSS) astrometric and spectroscopic binary processing \citep{gaiadr4astrometricbinary,gaiadr4BHsample}. 
These changes improve sensitivity to binaries with longer orbital periods, fainter apparent magnitudes, or smaller astrometric signals, and to systems at greater distances. 
Crucially, DR4 is the first Gaia release to provide epoch along-scan (AL) astrometry and single-transit measurements from the Radial Velocity Spectrometer (RVS). These data allow independent orbital refits and joint analyses with long-baseline ground-based observations. 
Using the DR4 NSS two-body solutions, \citet{gaiadr4BHsample} compiled a catalog of 126 dormant BH candidates (\texttt{gaiadr4.bh\_two\_body\_orbit}). The catalog uses the \texttt{confidence\_level} flag to distinguish three groups. Level~1 contains 26 high-confidence (``solid'') candidates, including Gaia~BH1, Gaia~BH2, Gaia~BH3, and 23 newly identified systems. Level~2 contains ``uncertain'' candidates with plausible orbital solutions that need further checks on companion masses, luminous primaries, or orbital constraints. Level~3 contains ``refuted'' or ``unreliable'' candidates ruled out because of spurious scan-angle signals, eclipses, luminous companions, or noisy measurements.
As \citet{gaiadr4BHsample} emphasize, independent ground-based spectroscopy remains vital for testing orbital solutions and characterizing the visible stars. Such tests are especially important for high-eccentricity or poorly constrained orbits, which are vulnerable to low-S/N RVS measurements.

In this work, we cross-match the Gaia DR4 black hole candidate catalog with LAMOST spectra and identify four systems with confidence levels 1 or 2. Section~\ref{sec:data} describes the sample, RV measurements, and orbital fits. Section~\ref{sec:results} presents a revised orbit and a lower companion mass for Gaia BHOI-027, spectroscopic evidence for a hot subdwarf in Gaia BH6, and single-epoch RV checks for Gaia BHOI-037 and Gaia BHOI-059. Section~\ref{sec:summ} summarizes the main findings.

\section{Data and methods} \label{sec:data}

\subsection{Sample Selection}
\label{sec:sample}

We cross-matched the 126 dormant black hole candidates in the Gaia DR4 \texttt{gaiadr4.bh\_two\_body\_orbit} catalog \citep{gaiadr4BHsample} with the LAMOST low-resolution (LRS; $R \sim 1800$) and medium-resolution (MRS; $R \sim 7500$) spectroscopic surveys \citep{2012RAA....12.1197C,2020arXiv200507210L} using a matching radius of 3 arcsec, yielding 17 matched targets. 
The LRS spectra cover a wavelength of $3700\text{--}9000\,\text{\AA}$, while the MRS spectra cover the range of $4950\text{--}5350\,\text{\AA}$ in the blue arm and $6300\text{--}6800\,\text{\AA}$ in the red arm.
We excluded 3 sources with low signal-to-noise ratios ($\mathrm{S/N} < 10$) and 10 sources that Gaia DR4 classified as refuted or unreliable (\texttt{confidence\_level = 3}). We retained the 4 remaining targets, with \texttt{confidence\_level} values of 1 or 2. 
These targets are Gaia BH6 (\texttt{source\_id} = 482419939396318208), Gaia BHOI-027 (\texttt{source\_id} = 1375023957225438976), Gaia BHOI-037 (\texttt{source\_id} = 1825519537883374080), and Gaia BHOI-059 (\texttt{source\_id} = 2232326539342829056).
We retrieved the available Gaia DR4 epoch AL astrometry and RVS velocities for orbit fitting and comparison.

\subsection{Radial Velocity Measurements}
\label{sec:rv_measurement}
We measured RVs by cross-correlating the spectra with MARCS atmosphere templates \citep{1975A&A....42..407G,2008A&A...486..951G} for BHOI-027 and BHOI-037 and with a BOSZ atmosphere template \citep{2017AJ....153..234B} for BHOI-059.
We also inspected the blue- and red-arm MRS cross-correlation functions of BHOI-027 and BHOI-037 for signatures of a double-lined spectroscopic binary (SB2) and found no reproducible secondary peaks.
We converted the velocities measured from the heliocentric wavelengths to the solar system barycentric frame used for the Gaia RVS velocities.
Table~\ref{tab:lamostrv} lists the spectra and the adopted RVs. 

\begin{deluxetable*}{lclcc}
\tablecaption{LAMOST Spectroscopic Observations and Barycentric Radial Velocities\label{tab:lamostrv}}
\tablehead{\colhead{Target} & \colhead{MJD (UTC)} &
\colhead{Mode} & \colhead{S/N} & \colhead{$\mathrm{RV}$ ($\mathrm{km\,s^{-1}}$)}}
\startdata
Gaia BHOI-027  & 57860.74744 & DR13 LRS & 97.0/135.1 & $-0.6\pm 1.3$ \\
 & 58186.86699 & DR13 MRS B & 12.3 & $+21.5\pm 0.9$ \\
 & 58186.86699 & DR13 MRS R & 17.1 & $+20.1\pm 2.9$ \\
 & 59294.84783 & DR13 MRS B & 24.9 & $+16.5\pm 0.5$ \\
 & 59294.84783 & DR13 MRS R & 39.8 & $+17.1\pm 1.1$ \\
 & 61124.79206 & DR14 MRS B & 31.5 & $+26.6\pm 0.5$ \\
 & 61124.79206 & DR14 MRS R & 44.6 & $+28.8\pm 1.1$ \\
 & 61150.81058 & DR14 LRS & 82.7/98.7 & $+26.2\pm 1.4$ \\
Gaia BH6  & 60319.54875 & DR13 LRS & 64.8/76.8 & \nodata \\
Gaia BHOI-037  & 60834.78542 & DR13 MRS B & 16.7 & $+10.9\pm 1.2$ \\
 & 60834.78542 & DR13 MRS R & 103.3 & $+9.2\pm 1.6$ \\
Gaia BHOI-059  & 60286.41622 & DR13 LRS & 127.2/122.3 & $-35.6\pm 0.8$ \\
\enddata
\tablecomments{Mid-exposure UTC times (MJD), observing modes, signal-to-noise ratios (given in the $g/r$ bands for LRS), and barycentric RVs (including the heliocentric-to-barycentric correction) for the LAMOST spectra. MRS entries correspond to the blue- and red-arm coadded spectra. 
}
\end{deluxetable*}

\subsection{Orbital Fitting}
\label{sec:orbit_fitting}

For BHOI-027, we jointly fitted the Gaia DR4 AL epoch astrometry and the five LAMOST barycentric RV measurements spanning the phase from 2017 to 2026. These RVs are measured from two LRS spectra and three MRS spectra.
At each MRS epoch, we combined the blue- and red-arm RVs using inverse-variance weights. To allow for possible inter-arm correlations, we adopted the weighted mean of the two arm uncertainties using the same weights.

We fitted a single Keplerian orbit by minimizing
\begin{equation}
\chi^2 =
\sum_{i=1}^{N_{\rm AL}}
\left(\frac{\eta_{i,\rm obs}-\eta_{i,\rm model}}
{\sigma_{{\rm AL},i}}\right)^2
+
\sum_{j=1}^{N_{\rm RV}}
\left(\frac{v_{j,\rm obs}-v_{j,\rm model}}
{\sigma_{{\rm RV},j}}\right)^2,
\end{equation}
where $\eta$ is the AL abscissa and $v$ is the barycentric RV. The 13 free parameters were the five astrometric parameters of the system barycenter, the seven orbital parameters $(a_0,i,\omega,\Omega,P,e,T_p)$, and the systemic velocity $\gamma$. Here $a_0$ is the angular semimajor axis of the photocenter orbit.

We assumed negligible companion flux in the Gaia $G$ band, so that the photocenter traces the visible star. We used the corrected parallax $\varpi_{\rm corr}=\varpi-\varpi_{\rm bias}$, where $\varpi_{\rm bias}$ is the catalog value \texttt{tentative\_parallax\_bias} \citep{gaiadr4BHsample}.
With $a_0$ and $\varpi_{\rm corr}$ in the same angular units, the semimajor axis of the visible star is
$a_1=(a_0/\varpi_{\rm corr})$\,AU. The astrometric orbit then fixes the RV semiamplitude,
\begin{equation}
K_1=\frac{2\pi a_1\sin i}{P\sqrt{1-e^2}}.
\end{equation}
We estimated $M_2$ from the astrometric mass function under the dark-companion approximation,
\begin{equation}
f_{M,a}=\frac{a_1^3}{P^2}=\frac{M_2^3}{(M_1+M_2)^2},
\end{equation}
where $a_1$ is in AU, $P$ is in yr, and masses are in $M_\odot$.
We compared the fiducial fit with an AL-only fit, fits using either MRS arm together with both LRS epochs, and a fit including the six Gaia RVS measurements with \texttt{rv\_validity\_flag = true}. 
We also repeated the joint fit with $K_1$ as an independent free parameter to test the RV amplitude predicted by the astrometric orbit.

For BHOI-037 and BHOI-059, we evaluated the published Gaia DR4 orbits in terms of the LAMOST observations. 
For BHOI-037, we drew $10\,000$ orbital parameter sets from a multivariate normal distribution using the published orbital solution and covariance. We evaluated the predicted RV at the LAMOST epoch for each draw.
For BHOI-059, we derived $K_1$ from the astrometric orbit under the same dark-companion approximation. The two astrometrically degenerate node choices predict opposite RV variations about $\gamma$. We used the 14 published HERMES RVs to select the node and fit $\gamma$ \citep{gaiadr4BHsample}.

\section{Results} \label{sec:results}

\begin{figure*}[ht!]
\plotone{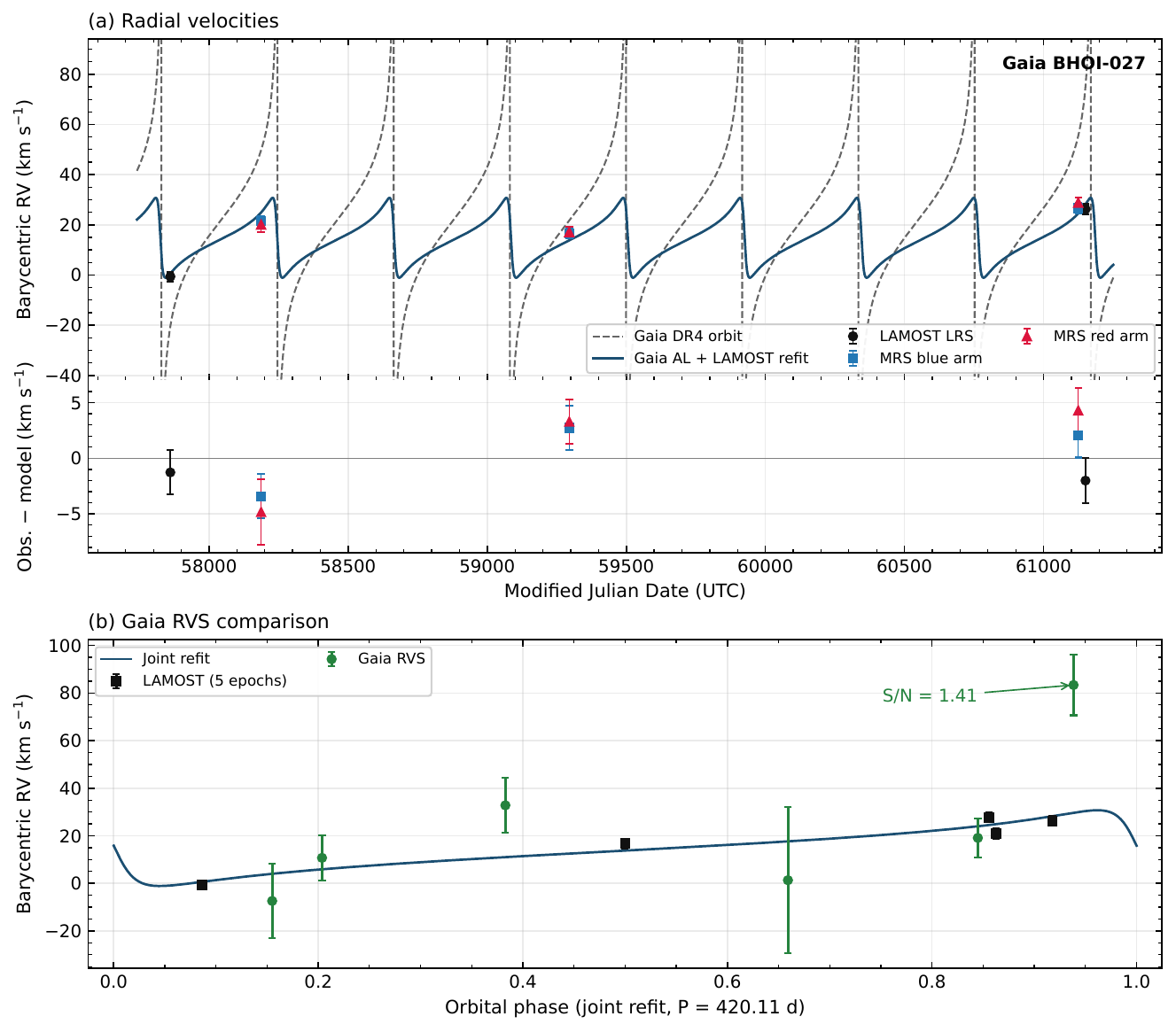}
\caption{{RVs of Gaia BHOI-027. (a) RVs from two LRS and three MRS epochs, compared with the published Gaia DR4 orbit (gray dashed) and a joint fit to Gaia AL astrometry and LAMOST velocities (solid blue). The lower strip shows the observed-minus-model residuals of the joint fit. The published curve extends beyond the plotted range near periastron. (b) Velocities folded on the joint ephemeris, with phase zero at periastron. Black squares show the five LAMOST epoch velocities used in the fit, with the two MRS arms combined at each epoch. Green circles show the six Gaia RVS measurements, excluded from the fiducial fit. The arrow marks the highest-velocity valid RVS point ($+83.37 \pm 12.73\,\mathrm{km\,s^{-1}}$, expected S/N = 1.41), which drives the eccentricity shift when RVS points are added. Error bars show the RV measurement uncertainties, combined by epoch for the LAMOST points in panel (b).}
\label{fig:1}}
\end{figure*}

\subsection{Gaia BHOI-027}
\label{sec:bhoi027}

Gaia BHOI-027 (\texttt{source\_id = 1375023957225438976}, \texttt{confidence\_level = 2}) has a published Gaia DR4
\texttt{AstroSpectroSB1} solution with $P=417.67\pm1.21\,\mathrm{d}$, $e=0.9895\pm0.0037$, $a_0=1.835\pm0.343\,\mathrm{mas}$, and
$K_1=260.2\pm39.5\,\mathrm{km\,s^{-1}}$.
The inferred companion mass is $M_2=3.65^{+3.27}_{-1.87}\,M_\odot$. 
The underlying pipeline sub-solutions, however, were flagged as \texttt{StochasticSB1} and \texttt{OrbitalPoorlyConstrained} in \texttt{nss\_two\_body\_orbit}.

Figure~\ref{fig:1}(a) compares the eight individual LAMOST RVs with the published orbit and our joint fit. 
Figure~\ref{fig:1}(b) shows the five epoch velocities used in the fit, with the two MRS arms combined at each epoch. 
The spectra are shown in Appendix Figure~\ref{fig:app}.
The LAMOST velocities span only $\sim30\,\mathrm{km\,s^{-1}}$ and are inconsistent with the published orbit.
At four of the five epochs, the LAMOST velocities differ from the published RV curve by approximately $20$--$49\,\mathrm{km\,s^{-1}}$.
The largest discrepancy occurs on 2026 April 20, near the predicted periastron. The measured RV was $+26.2\pm1.4\,\mathrm{km\,s^{-1}}$, about $49\,\mathrm{km\,s^{-1}}$ below the predicted $+75.09\,\mathrm{km\,s^{-1}}$.

We jointly fitted 100 Gaia DR4 AL transits and five epochs of LAMOST RVs.
The best-fit orbit has $P=420.1\,\mathrm{d}$, $e=0.725$, $a_0=0.389\,\mathrm{mas}$, and $i=83.4^\circ$. 
The systemic velocity is $\gamma=+14.1\,\mathrm{km\,s^{-1}}$ and the RV semiamplitude is $K_1=15.9\,\mathrm{km\,s^{-1}}$ (Table~\ref{tab:bhoi027orbit}). 
The reduced $\chi^2$ is 1.17, and the AL residual rms is $0.053\,\mathrm{mas}$. The AL-only fit gives similar parameters, with $P=420.905\,\mathrm{d}$, $e=0.7308$, and $a_0=0.395\,\mathrm{mas}$. 
Using only the blue or red MRS arm together with both LRS epochs gives $K_1=15.71$ or $16.31\,\mathrm{km\,s^{-1}}$, respectively. 

Of the 54 Gaia RVS measurements, 49 have reported RVs. Only six of those are flagged as valid (\texttt{rv\_validity\_flag = true}), with expected S/N of 0.66--1.78. Adding these six measurements to the fiducial data gives $e=0.76$ and $K_1=17.9\,\mathrm{km\,s^{-1}}$. 
This shift is driven by a single measurement, $+83.37\pm12.73\,\mathrm{km\,s^{-1}}$.
Omitting this point gives $e=0.72$ and $K_1=15.8\,\mathrm{km\,s^{-1}}$, close to the fiducial values.
The low-amplitude orbit is therefore not driven by the RVS data, while the sensitivity to a single low-S/N RVS point suggests that such measurements may underlie the published extreme-eccentricity solution.

From the LAMOST spectra, we classify the visible star as an F8 main-sequence or slightly evolved star. 
The spectra give $T_{\mathrm{eff}} \simeq 5930\text{--}5990\,\mathrm{K}$, $\log g \simeq 4.14\text{--}4.21$, and $[\mathrm{Fe/H}]$ between $-0.57$ and $-0.44$. 
The CCFs are single-peaked at all three MRS epochs. 

After applying the parallax zero-point correction, we obtain an astrometric mass function of $f_{M,a} = 0.059\,M_\odot$. Adopting the Gaia DR4 primary
mass of $M_1 = 0.95 \pm 0.08\,M_\odot$, we infer $M_2 = 0.50 \pm 0.06\,M_\odot$ under the dark-companion approximation.
Across the sensitivity tests, the inferred companion mass ranges from $0.49$ to $0.53\,M_\odot$. This mass disfavors a high-mass BH and is compatible with either a typical white dwarf or a faint low-mass main-sequence star.

Companion light can alter the photocenter orbit and bias the companion mass inferred from astrometry alone. 
The LAMOST velocities, which trace the visible star directly, provide an independent check. 
Allowing $K_1$ to vary freely in the joint fit gives $16.6\,\mathrm{km\,s^{-1}}$, consistent with the $16.3\,\mathrm{km\,s^{-1}}$ predicted by the AL-only orbit under the dark-companion approximation. 
This agreement supports the dark-companion approximation and hence the low companion mass.
Ultraviolet photometry or broader SED coverage could help distinguish a white dwarf from a low-mass main-sequence companion.

\begin{deluxetable*}{lrrrrrrr}
\tablecaption{Orbital Solutions and Sensitivity Tests for Gaia BHOI-027\label{tab:bhoi027orbit}}
\tablehead{\colhead{Data and fit} & \colhead{$P$ (days)} & \colhead{$e$} &
\colhead{$i$ (deg)} & \colhead{$a_0$ (mas)} & \colhead{$K_1$ ($\mathrm{km\,s^{-1}}$)} &
\colhead{$\gamma$ ($\mathrm{km\,s^{-1}}$)} & \colhead{$M_2$ ($M_\odot$)}}
\startdata
Gaia DR4 official (\texttt{AstroSpectroSB1})
  & $417.7\pm1.2$ & $0.9895\pm0.0037$ & $88.12\pm0.75$
  & $1.83\pm0.34$ & $260\pm40$ & $21.1\pm3.8$ & $3.65^{+3.27}_{-1.87}$ \\
Gaia AL only
  & $420.9\pm1.7$ & $0.73\pm0.10$ & $83.7\pm1.9$
  & $0.395\pm0.069$ & \nodata & \nodata & $0.51\pm0.12$ \\
Gaia AL + all LAMOST (fiducial)
  & $420.1\pm1.1$ & $0.725\pm0.060$ & $83.4\pm1.8$
  & $0.389\pm0.036$ & $15.9\pm2.8$ & $14.1\pm1.1$ & $0.50\pm0.06$ \\
Gaia AL + LAMOST (blue arm + LRS)
  & $420.2\pm1.1$ & $0.721\pm0.061$ & $83.4\pm1.9$
  & $0.386\pm0.036$ & $15.7\pm2.8$ & $13.7\pm1.1$ & $0.49\pm0.06$ \\
Gaia AL + LAMOST (red arm + LRS)
  & $420.1\pm1.1$ & $0.731\pm0.059$ & $83.5\pm1.8$
  & $0.394\pm0.037$ & $16.3\pm2.9$ & $14.6\pm1.1$ & $0.51\pm0.06$ \\
Gaia AL + LAMOST + valid Gaia RVS
  & $420.8\pm1.1$ & $0.760\pm0.057$ & $83.8\pm1.8$
  & $0.414\pm0.042$ & $17.9\pm3.5$ & $14.4\pm1.1$ & $0.53\pm0.07$ \\
\enddata
\tablecomments{The first row gives the published Gaia DR4 solution and catalog companion mass. The remaining rows give point estimates from our refits, with $M_2$ computed under the dark-companion approximation adopting $M_1 = 0.95\,M_\odot$ and the Gaia DR4 parallax zero-point correction (\texttt{tentative\_parallax\_bias}). The fiducial solution uses the five LAMOST epoch RVs shown in Figure~\ref{fig:1}, and the final row additionally includes the six Gaia RVS transits with \texttt{rv\_validity\_flag = true}.}
\end{deluxetable*}

\subsection{Gaia BH6}
\label{sec:bh6}

\begin{figure*}[ht!]
\plotone{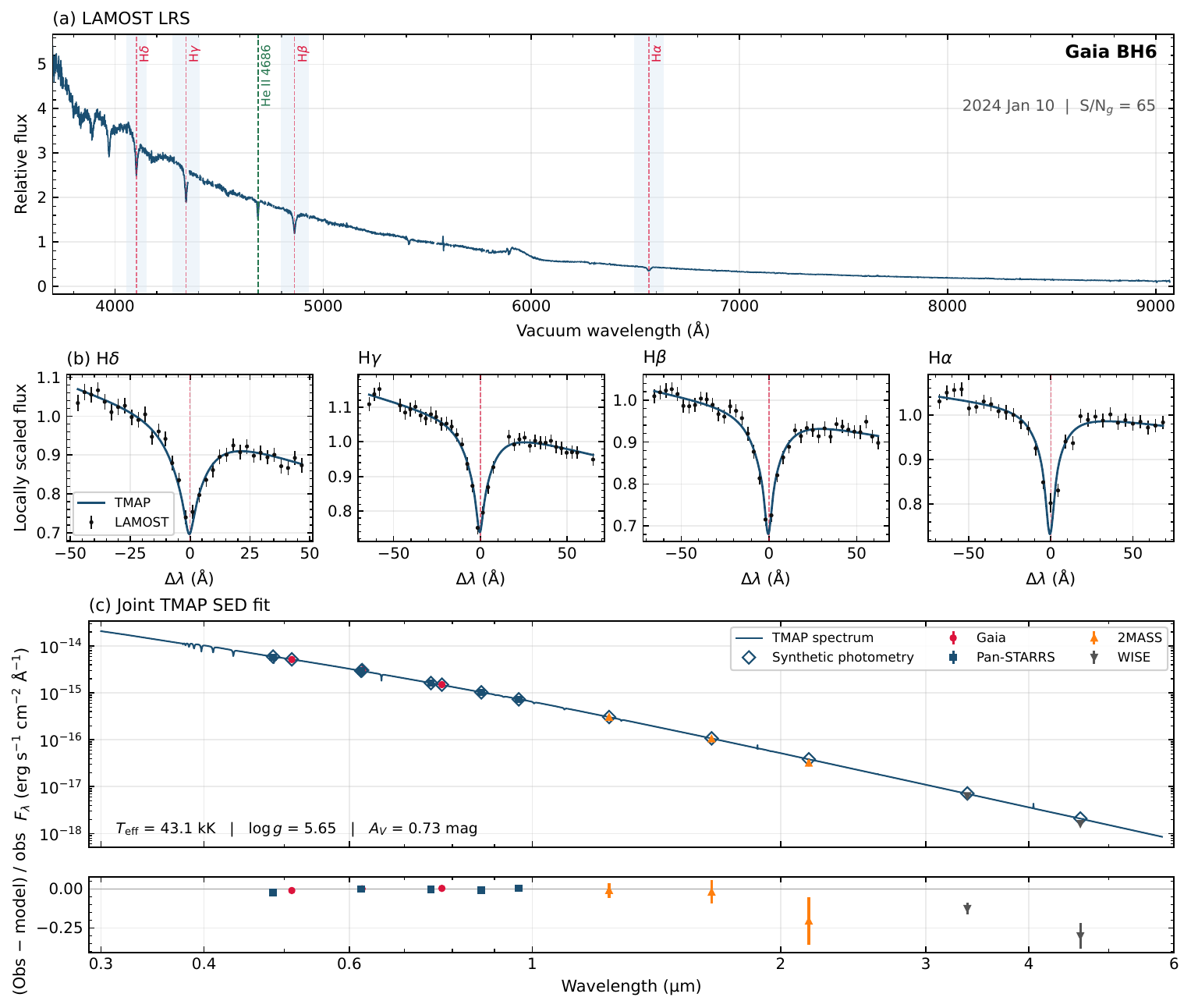}
\caption{LAMOST LRS spectrum and SED fitting results of the visible star in Gaia BH6. (a) The spectrum obtained on 2024 January 10, with the four Balmer fitting windows shaded and the vertical dashed line marking \ion{He}{2}~$4686\,\mathrm{\AA}$. (b) Locally scaled profiles of H$\delta$, H$\gamma$, H$\beta$, and H$\alpha$ compared with the joint pure-hydrogen, non-LTE TMAP model. Spectral error bars include the adopted 1\% relative-flux error floor. (c) The joint model spectrum and synthetic band fluxes (open diamonds), compared with photometric measurements from Gaia, Pan-STARRS, 2MASS, and AllWISE. The lower strip shows fractional residuals, $(F_{\rm obs}-F_{\rm model})/F_{\rm obs}$.
\label{fig:2}}
\end{figure*}

Gaia BH6 (\texttt{source\_id = 482419939396318208}, \texttt{confidence\_level = 1}) has a purely astrometric orbit in Gaia DR4 with $P=2951\pm276\,\mathrm{d}$ and $a_0=10.5\pm1.2\,\mathrm{mas}$. The catalog gives a companion mass of $M_2=9.80^{+1.67}_{-1.57}\,M_\odot$ and identifies the visible star as a likely hot subdwarf from its color and luminosity \citep{gaiadr4BHsample}.

Figure~\ref{fig:2}(a) shows the LAMOST DR13 LRS spectrum obtained on 2024 January 10. 
Panels (b) and (c) show the joint fit of a pure-hydrogen non-LTE TMAP model \citep{2003ASPC..288...31W} to the H$\alpha$--H$\delta$ line profiles and multi-band photometric data from Gaia, Pan-STARRS \citep{2016arXiv161205560C}, 2MASS \citep{2006AJ....131.1163S}, and AllWISE \citep{2010AJ....140.1868W}. 
The reference fit gives posterior medians of $T_{\rm eff}=(43{,}100\pm1{,}300)\,\mathrm{K}$, $\log g=5.65\pm0.10$, and $A_V=0.728^{+0.037}_{-0.045}\,\mathrm{mag}$. Using the corrected DR4 parallax, we infer $R=0.120^{+0.003}_{-0.003}\,R_\odot$. 
Across fits, the posterior median $T_{\rm eff}$ ranges from about $38$ to $46\,\mathrm{kK}$, and the posterior median $\log g$ ranges from about $5.2$ to $5.8$.
The \ion{He}{2} absorption and the joint fit support a hot subdwarf classification for the visible star. The helium abundance and precise spectroscopic subtype remain undetermined.

The two nearest known black holes, Gaia BH27 at 129 pc and Gaia BH21 at approximately 200 pc, both have white dwarf
companions \citep{elbadry2026magneticwhitedwarfmerger,gaiadr4BHsample}. 
Hot subdwarfs are stripped stars that can evolve into white dwarfs \citep{2002MNRAS.336..449H}. If the unseen companion in Gaia BH6 is a black hole, the system could be a progenitor of a black hole--white dwarf binary. Higher-resolution spectroscopy fitted with hydrogen and helium atmosphere models would help refine the atmospheric parameters and determine the spectroscopic subtype.

\subsection{Gaia BHOI-037}
\label{sec:bhoi037}

\begin{figure}[ht!]
\centering
\includegraphics[width=0.65\textwidth]{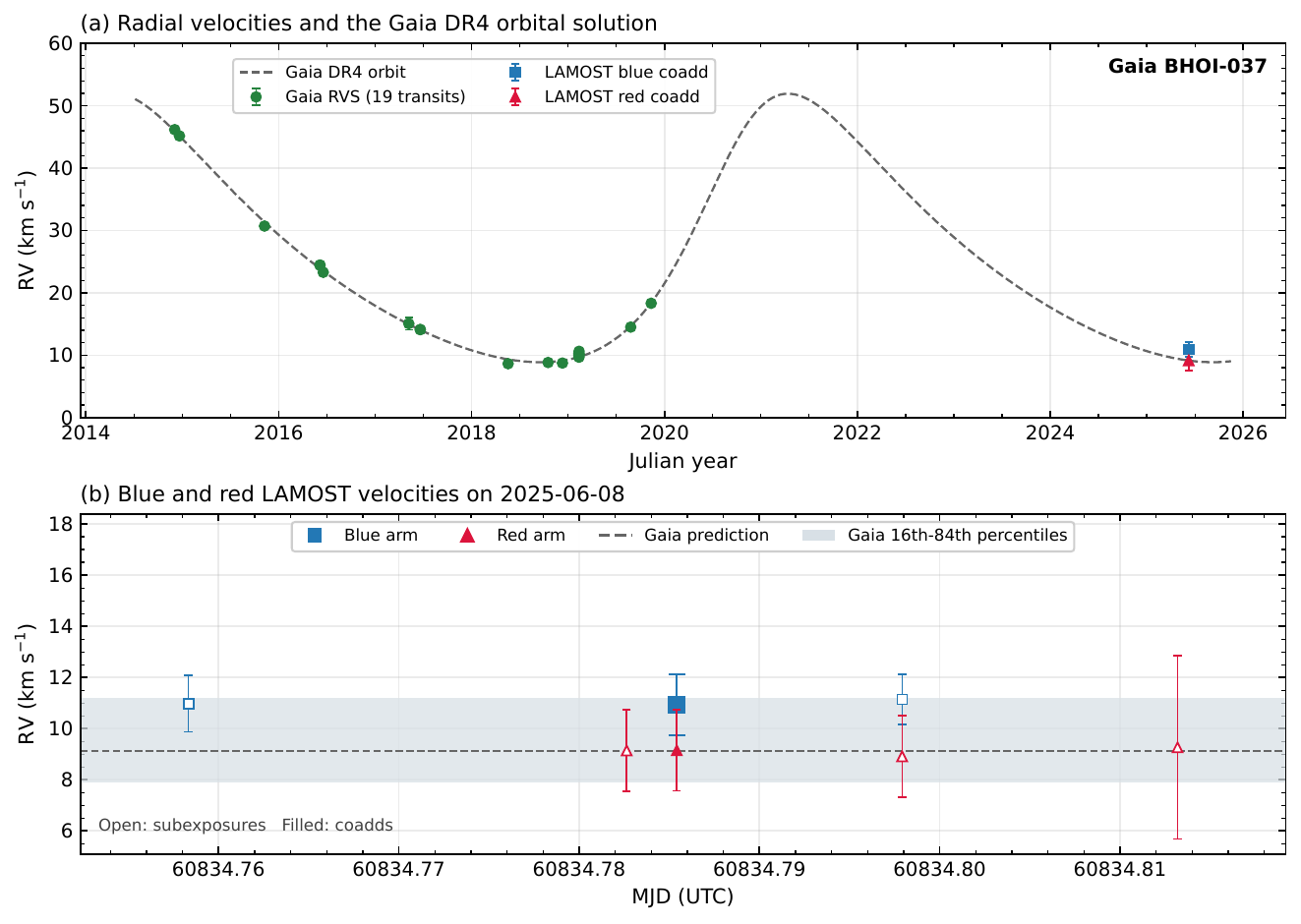}
\caption{RVs of Gaia BHOI-037. (a) The published Gaia DR4 orbital solution (dashed curve), 19 Gaia RVS transit velocities, and the blue- and red-arm LAMOST MRS RVs. (b) LAMOST velocities on 2025 June 8, shown in MJD. Open symbols denote individual subexposures and filled symbols denote coadds. The third blue-arm subexposure is omitted because of its low S/N (1.36). Error bars show the RV measurement uncertainties. The dashed line is the Gaia best-fit prediction, $+9.14~{\rm km\,s^{-1}}$. The shaded band spans the 16th--84th percentiles ($+7.89$ to $+11.19~{\rm km\,s^{-1}}$) of the RV predicted at the coadd epoch from 10,000 multivariate normal draws using the published Gaia orbital parameters and their covariance matrix.
\label{fig:3}}
\end{figure}

Gaia BHOI-037 (\texttt{source\_id = 1825519537883374080}, \texttt{confidence\_level = 2}) has a published Gaia DR4 \texttt{AstroSpectroSB1} solution with $P=2546.6\,\mathrm{d}$. The visible star ($G=11.20$, $G_{\rm BP}-G_{\rm RP}=3.50$)
is classified as a long-period variable.

Figure~\ref{fig:3} compares the published Gaia orbit with the LAMOST MRS velocities obtained on 2025 June 8. The RVs from the blue- and red-arm coadded spectra are $+10.9\pm 1.2$ and $+9.2\pm 1.6\, \mathrm{km\,s^{-1}}$, respectively (Table~\ref{tab:lamostrv}). The individual subexposures give similar velocities within each arm. At the coadd epoch (MJD 60834.78542 UTC), the Gaia orbit predicts $+9.14\,\mathrm{km\,s^{-1}}$, with 16th--84th percentiles of $+7.89$ to $+11.19\,\mathrm{km\,s^{-1}}$. 
The RVs from both arms agree with the predicted value. At this epoch, the predicted RV is $16.93\,\mathrm{km\,s^{-1}}$ below the published systemic velocity $\gamma=+26.07\,\mathrm{km\,s^{-1}}$. This offset is comparable to the orbital semiamplitude $K_1=21.53\,\mathrm{km\,s^{-1}}$.
The red-arm coadded spectrum ($\mathrm{S/N}=103.3$) measures an RV consistent with this predicted offset. 

The blue- and red-arm coadded spectra and their usable subexposures sample a single phase of the $P\simeq2547\,\mathrm{d}$ orbit. 
Multi-epoch RV monitoring over several years is needed to distinguish orbital motion from red giant pulsations and to determine the nature of the companion.

\subsection{Gaia BHOI-059}
\label{sec:bhoi059}

Gaia BHOI-059 (\texttt{source\_id = 2232326539342829056}, \texttt{confidence\_level = 2}) has a purely astrometric Gaia DR4 orbit with $P=141.57\,\mathrm{d}$ and $a_0=0.440\pm0.010\,\mathrm{mas}$. Adopting $M_1=3.92\,M_\odot$, the catalog gives $M_2=8.09^{+0.48}_{-0.49}\,M_\odot$. 
The LAMOST pipeline classifies the LRS spectrum from 2023 December 8 as B6. The spectrum shows H$\alpha$ absorption.

\begin{figure}[ht!]
\centering
\includegraphics[width=0.65\textwidth]{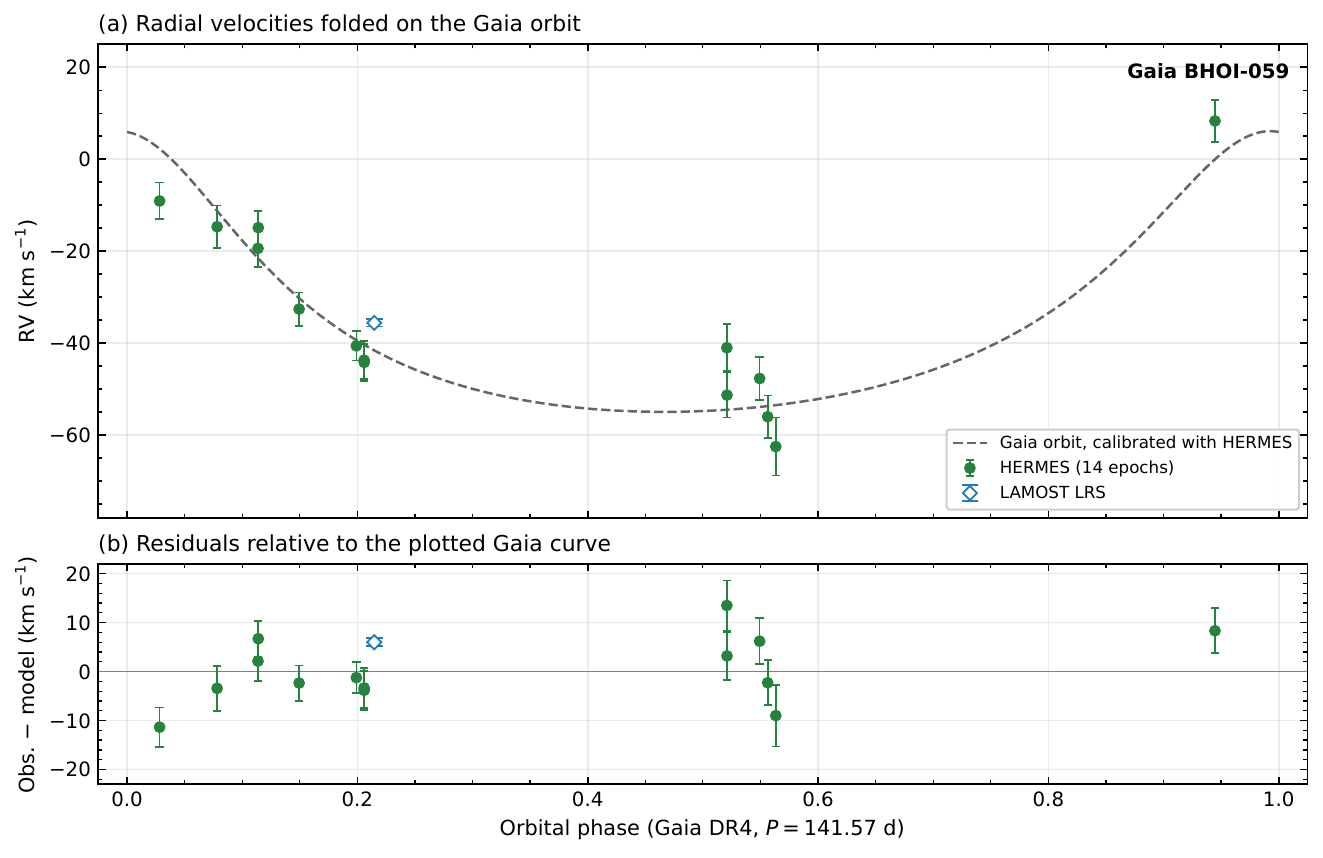}
\caption{RVs of Gaia BHOI-059 folded on the published Gaia DR4 astrometric period of 141.57 days. (a) The Gaia orbital projection (gray dashed), 14 HERMES velocities from \citet{gaiadr4BHsample}, and the 2023 December 8 LAMOST LRS velocity. The HERMES velocities select the node orientation and set the systemic velocity of the plotted curve. (b) Observed-minus-model residuals.
\label{fig:4}}
\end{figure}

Figure~\ref{fig:4}(a) compares the LAMOST and HERMES velocities with the Gaia astrometric orbit, folded on the published period.
We used the 14 HERMES RVs reported in Table D.1 of \citet{gaiadr4BHsample} to select the orbital node and fit the systemic velocity $\gamma$. 
At the LAMOST epoch, the resulting curve predicts an RV of $-41.6\,\mathrm{km\,s^{-1}}$, while the LAMOST measurement gives an RV of $-35.6\pm0.8\,\mathrm{km\,s^{-1}}$.
The quoted uncertainty is the formal RV extraction error.
The residuals in Figure~\ref{fig:4}(b) show that the LAMOST point lies $6.0\,\mathrm{km\,s^{-1}}$ above the prediction, comparable to the HERMES residual rms of $6.6\,\mathrm{km\,s^{-1}}$. 
The LAMOST measurement thus provides an independent check at one orbital phase. 
Higher-resolution, multi-epoch spectroscopy would test the RV curve.

\section{Summary} \label{sec:summ}
We cross-matched the Gaia DR4 dormant BH candidate catalog with LAMOST spectra and analyzed the four high-S/N candidates with \texttt{confidence\_level = 1} or \texttt{2}. Our main findings are as follows:

\begin{enumerate}
\item Gaia BHOI-027: Five LAMOST epochs from 2017--2026 (two LRS and three MRS visits) deviate by $20\text{--}49\,\mathrm{km\,s^{-1}}$ from the published Gaia DR4 extreme-eccentricity solution ($M_2 = 3.65\,M_\odot$). A joint fit of 100 Gaia AL astrometric transits and the five LAMOST barycentric RV epochs yields a low-amplitude orbit with $P = 420.1\,\mathrm{d}$, $e = 0.725$, $a_0 = 0.389\,\mathrm{mas}$, and $K_1 = 15.9\,\mathrm{km\,s^{-1}}$. This solution remains stable across AL-only, single-arm, and Gaia RVS sensitivity tests, and a free-$K_1$ joint fit ($16.6\,\mathrm{km\,s^{-1}}$) matches the AL-only dark-companion prediction ($16.3\,\mathrm{km\,s^{-1}}$). Together with single-peaked MRS CCFs, the revised orbit implies a conditional companion mass of $M_2 \approx 0.50\,M_\odot$ ($0.49\text{--}0.53\,M_\odot$), consistent with a white dwarf or a faint low-mass main-sequence star rather than a BH.

\item Gaia BH6: The LAMOST LRS spectrum shows \ion{He}{2} absorption, and a joint pure-hydrogen non-LTE TMAP fit to the $\mathrm{H}\alpha$--$\mathrm{H}\delta$  profiles and multiband photometry yields $T_{\mathrm{eff}} = 43.1\,\mathrm{kK}$, $\log g = 5.65$, and $R = 0.120\,R_\odot$. These results support the identification of the visible star orbiting the $9.8\,M_\odot$ dark companion as a hot subdwarf, with its helium abundance and exact subtype remaining to be determined from higher-resolution spectroscopy.

\item Gaia BHOI-037: On 2025 June 8, the LAMOST MRS blue- and red-arm coadded spectra ($+10.9 \pm 1.2$ and $+9.2 \pm 1.6\,\mathrm{km\,s^{-1}}$) and their usable subexposures agree with the Gaia DR4 orbital prediction ($+9.1\,\mathrm{km\,s^{-1}}$, 16th--84th percentiles $+7.9$ to $+11.2\,\mathrm{km\,s^{-1}}$), testing a $\sim 17\,\mathrm{km\,s^{-1}}$ excursion below $\gamma$ at one orbital phase. Multi-year RV monitoring is still required to separate orbital motion from pulsations of the red giant.

\item Gaia BHOI-059: The LAMOST LRS spectrum taken on 2023 December 8 (classified as B6, with $\mathrm{H}\alpha$ in absorption) yields an RV of $-35.6 \pm 0.8\,\mathrm{km\,s^{-1}}$, lying $6.0\,\mathrm{km\,s^{-1}}$ above the Gaia+HERMES orbital prediction ($-41.6\,\mathrm{km\,s^{-1}}$) and comparable to the HERMES residual rms ($6.6\,\mathrm{km\,s^{-1}}$), providing an independent check at one orbital phase.

\end{enumerate}

\begin{acknowledgments}
This work is supported by the National Natural Science Foundation of China (NSFC grants 12288102 \& 12033003) and the Ma Huateng Foundation. 
This work made use of the data from LAMOST (Large Sky Area Multi-Object Fiber Spectroscopic Telescope, also known as the Guoshoujing Telescope) (https://cstr.cn/31118.02.LAMOST ). LAMOST is a Chinese national mega-science facility, operated by the National Astronomical Observatories, Chinese Academy of Sciences.
This work has made use of data from the European Space Agency (ESA) mission Gaia (\url{https://www.cosmos.esa.int/gaia}), processed by the Gaia Data Processing and Analysis Consortium (DPAC, \url{https://www.cosmos.esa.int/web/gaia/dpac/consortium}). Funding for the DPAC has been provided by national institutions, in particular the institutions participating in the Gaia Multilateral Agreement.
\end{acknowledgments}

\begin{contribution}

\end{contribution}

\software{astropy \citep{2013A&A...558A..33A,2018AJ....156..123A,2022ApJ...935..167A}, 
numpy \citep{2011CSE....13b..22V},
matplotlib \citep{2007CSE.....9...90H},
scipy \citep{2020NaMet..17..261V},
emcee \citep{2013PASP..125..306F}
}

\begin{figure}[ht!]
\centering
\includegraphics[width=0.75\textwidth]{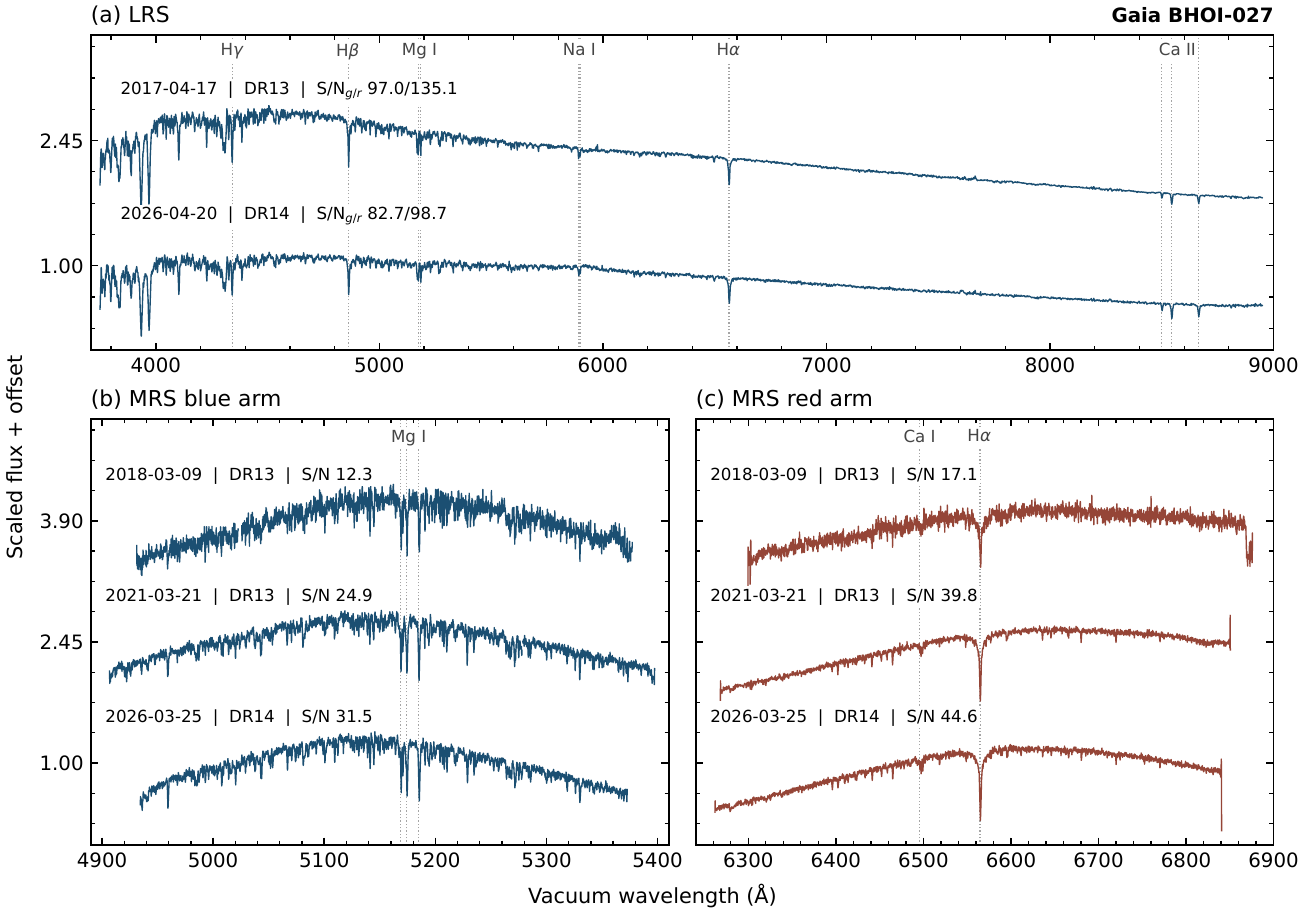}
\caption{LAMOST spectra of Gaia BHOI-027 at the five epochs. (a) The two LRS spectra. (b) and (c) The
blue- and red-arm MRS coadded spectra at the other three epochs.
Dotted lines mark the vacuum rest wavelengths of selected absorption features.}
\label{fig:app}
\end{figure}

\appendix
Figure~\ref{fig:app} shows the LAMOST spectra
of Gaia BHOI-027 at the five epochs used for the RV analysis.

\bibliography{sample701}{}

@ARTICLE{2022ApJ...935..167A,
       author = {{Astropy Collaboration} and {Price-Whelan}, Adrian M. and {Lim}, Pey Lian and {Earl}, Nicholas and {Starkman}, Nathaniel and {Bradley}, Larry and {Shupe}, David L. and {Patil}, Aarya A. and {Corrales}, Lia and {Brasseur}, C.~E. and {N{\"o}the}, Maximilian and {Donath}, Axel and {Tollerud}, Erik and {Morris}, Brett M. and {Ginsburg}, Adam and {Vaher}, Eero and {Weaver}, Benjamin A. and {Tocknell}, James and {Jamieson}, William and {van Kerkwijk}, Marten H. and {Robitaille}, Thomas P. and {Merry}, Bruce and {Bachetti}, Matteo and {G{\"u}nther}, H. Moritz and {Aldcroft}, Thomas L. and {Alvarado-Montes}, Jaime A. and {Archibald}, Anne M. and {B{\'o}di}, Attila and {Bapat}, Shreyas and {Barentsen}, Geert and {Baz{\'a}n}, Juanjo and {Biswas}, Manish and {Boquien}, M{\'e}d{\'e}ric and {Burke}, D.~J. and {Cara}, Daria and {Cara}, Mihai and {Conroy}, Kyle E. and {Conseil}, Simon and {Craig}, Matthew W. and {Cross}, Robert M. and {Cruz}, Kelle L. and {D'Eugenio}, Francesco and {Dencheva}, Nadia and {Devillepoix}, Hadrien A.~R. and {Dietrich}, J{\"o}rg P. and {Eigenbrot}, Arthur Davis and {Erben}, Thomas and {Ferreira}, Leonardo and {Foreman-Mackey}, Daniel and {Fox}, Ryan and {Freij}, Nabil and {Garg}, Suyog and {Geda}, Robel and {Glattly}, Lauren and {Gondhalekar}, Yash and {Gordon}, Karl D. and {Grant}, David and {Greenfield}, Perry and {Groener}, Austen M. and {Guest}, Steve and {Gurovich}, Sebastian and {Handberg}, Rasmus and {Hart}, Akeem and {Hatfield-Dodds}, Zac and {Homeier}, Derek and {Hosseinzadeh}, Griffin and {Jenness}, Tim and {Jones}, Craig K. and {Joseph}, Prajwel and {Kalmbach}, J. Bryce and {Karamehmetoglu}, Emir and {Ka{\l}uszy{\'n}ski}, Miko{\l}aj and {Kelley}, Michael S.~P. and {Kern}, Nicholas and {Kerzendorf}, Wolfgang E. and {Koch}, Eric W. and {Kulumani}, Shankar and {Lee}, Antony and {Ly}, Chun and {Ma}, Zhiyuan and {MacBride}, Conor and {Maljaars}, Jakob M. and {Muna}, Demitri and {Murphy}, N.~A. and {Norman}, Henrik and {O'Steen}, Richard and {Oman}, Kyle A. and {Pacifici}, Camilla and {Pascual}, Sergio and {Pascual-Granado}, J. and {Patil}, Rohit R. and {Perren}, Gabriel I. and {Pickering}, Timothy E. and {Rastogi}, Tanuj and {Roulston}, Benjamin R. and {Ryan}, Daniel F. and {Rykoff}, Eli S. and {Sabater}, Jose and {Sakurikar}, Parikshit and {Salgado}, Jes{\'u}s and {Sanghi}, Aniket and {Saunders}, Nicholas and {Savchenko}, Volodymyr and {Schwardt}, Ludwig and {Seifert-Eckert}, Michael and {Shih}, Albert Y. and {Jain}, Anany Shrey and {Shukla}, Gyanendra and {Sick}, Jonathan and {Simpson}, Chris and {Singanamalla}, Sudheesh and {Singer}, Leo P. and {Singhal}, Jaladh and {Sinha}, Manodeep and {Sip{\H{o}}cz}, Brigitta M. and {Spitler}, Lee R. and {Stansby}, David and {Streicher}, Ole and {{\v{S}}umak}, Jani and {Swinbank}, John D. and {Taranu}, Dan S. and {Tewary}, Nikita and {Tremblay}, Grant R. and {de Val-Borro}, Miguel and {Van Kooten}, Samuel J. and {Vasovi{\'c}}, Zlatan and {Verma}, Shresth and {de Miranda Cardoso}, Jos{\'e} Vin{\'\i}cius and {Williams}, Peter K.~G. and {Wilson}, Tom J. and {Winkel}, Benjamin and {Wood-Vasey}, W.~M. and {Xue}, Rui and {Yoachim}, Peter and {Zhang}, Chen and {Zonca}, Andrea and {Astropy Project Contributors}},
        title = "{The Astropy Project: Sustaining and Growing a Community-oriented Open-source Project and the Latest Major Release (v5.0) of the Core Package}",
      journal = {\apj},
         year = 2022,
        month = aug,
       volume = {935},
       number = {2},
          eid = {167},
        pages = {167},
          doi = {10.3847/1538-4357/ac7c74},
archivePrefix = {arXiv},
       eprint = {2206.14220},
 primaryClass = {astro-ph.IM},
       adsurl = {https://ui.adsabs.harvard.edu/abs/2022ApJ...935..167A}
}

@ARTICLE{2018AJ....156..123A,
       author = {{Astropy Collaboration} and {Price-Whelan}, A.~M. and {Sip{\H{o}}cz}, B.~M. and {G{\"u}nther}, H.~M. and {Lim}, P.~L. and {Crawford}, S.~M. and {Conseil}, S. and {Shupe}, D.~L. and {Craig}, M.~W. and {Dencheva}, N. and {Ginsburg}, A. and {VanderPlas}, J.~T. and {Bradley}, L.~D. and {P{\'e}rez-Su{\'a}rez}, D. and {de Val-Borro}, M. and {Aldcroft}, T.~L. and {Cruz}, K.~L. and {Robitaille}, T.~P. and {Tollerud}, E.~J. and {Ardelean}, C. and {Babej}, T. and {Bach}, Y.~P. and {Bachetti}, M. and {Bakanov}, A.~V. and {Bamford}, S.~P. and {Barentsen}, G. and {Barmby}, P. and {Baumbach}, A. and {Berry}, K.~L. and {Biscani}, F. and {Boquien}, M. and {Bostroem}, K.~A. and {Bouma}, L.~G. and {Brammer}, G.~B. and {Bray}, E.~M. and {Breytenbach}, H. and {Buddelmeijer}, H. and {Burke}, D.~J. and {Calderone}, G. and {Cano Rodr{\'\i}guez}, J.~L. and {Cara}, M. and {Cardoso}, J.~V.~M. and {Cheedella}, S. and {Copin}, Y. and {Corrales}, L. and {Crichton}, D. and {D'Avella}, D. and {Deil}, C. and {Depagne}, {\'E}. and {Dietrich}, J.~P. and {Donath}, A. and {Droettboom}, M. and {Earl}, N. and {Erben}, T. and {Fabbro}, S. and {Ferreira}, L.~A. and {Finethy}, T. and {Fox}, R.~T. and {Garrison}, L.~H. and {Gibbons}, S.~L.~J. and {Goldstein}, D.~A. and {Gommers}, R. and {Greco}, J.~P. and {Greenfield}, P. and {Groener}, A.~M. and {Grollier}, F. and {Hagen}, A. and {Hirst}, P. and {Homeier}, D. and {Horton}, A.~J. and {Hosseinzadeh}, G. and {Hu}, L. and {Hunkeler}, J.~S. and {Ivezi{\'c}}, {\v{Z}}. and {Jain}, A. and {Jenness}, T. and {Kanarek}, G. and {Kendrew}, S. and {Kern}, N.~S. and {Kerzendorf}, W.~E. and {Khvalko}, A. and {King}, J. and {Kirkby}, D. and {Kulkarni}, A.~M. and {Kumar}, A. and {Lee}, A. and {Lenz}, D. and {Littlefair}, S.~P. and {Ma}, Z. and {Macleod}, D.~M. and {Mastropietro}, M. and {McCully}, C. and {Montagnac}, S. and {Morris}, B.~M. and {Mueller}, M. and {Mumford}, S.~J. and {Muna}, D. and {Murphy}, N.~A. and {Nelson}, S. and {Nguyen}, G.~H. and {Ninan}, J.~P. and {N{\"o}the}, M. and {Ogaz}, S. and {Oh}, S. and {Parejko}, J.~K. and {Parley}, N. and {Pascual}, S. and {Patil}, R. and {Patil}, A.~A. and {Plunkett}, A.~L. and {Prochaska}, J.~X. and {Rastogi}, T. and {Reddy Janga}, V. and {Sabater}, J. and {Sakurikar}, P. and {Seifert}, M. and {Sherbert}, L.~E. and {Sherwood-Taylor}, H. and {Shih}, A.~Y. and {Sick}, J. and {Silbiger}, M.~T. and {Singanamalla}, S. and {Singer}, L.~P. and {Sladen}, P.~H. and {Sooley}, K.~A. and {Sornarajah}, S. and {Streicher}, O. and {Teuben}, P. and {Thomas}, S.~W. and {Tremblay}, G.~R. and {Turner}, J.~E.~H. and {Terr{\'o}n}, V. and {van Kerkwijk}, M.~H. and {de la Vega}, A. and {Watkins}, L.~L. and {Weaver}, B.~A. and {Whitmore}, J.~B. and {Woillez}, J. and {Zabalza}, V. and {Astropy Contributors}},
        title = "{The Astropy Project: Building an Open-science Project and Status of the v2.0 Core Package}",
      journal = {\aj},
         year = 2018,
        month = sep,
       volume = {156},
       number = {3},
          eid = {123},
        pages = {123},
          doi = {10.3847/1538-3881/aabc4f},
archivePrefix = {arXiv},
       eprint = {1801.02634},
 primaryClass = {astro-ph.IM},
       adsurl = {https://ui.adsabs.harvard.edu/abs/2018AJ....156..123A}
}

@ARTICLE{2013A&A...558A..33A,
       author = {{Astropy Collaboration} and {Robitaille}, Thomas P. and
         {Tollerud}, Erik J. and {Greenfield}, Perry and {Droettboom}, Michael and
         {Bray}, Erik and {Aldcroft}, Tom and {Davis}, Matt and
         {Ginsburg}, Adam and {Price-Whelan}, Adrian M. and
         {Kerzendorf}, Wolfgang E. and {Conley}, Alexander and {Crighton}, Neil and
         {Barbary}, Kyle and {Muna}, Demitri and {Ferguson}, Henry and
         {Grollier}, Fr{\'e}d{\'e}ric and {Parikh}, Madhura M. and
         {Nair}, Prasanth H. and {Unther}, Hans M. and {Deil}, Christoph and
         {Woillez}, Julien and {Conseil}, Simon and {Kramer}, Roban and
         {Turner}, James E.~H. and {Singer}, Leo and {Fox}, Ryan and
         {Weaver}, Benjamin A. and {Zabalza}, Victor and {Edwards}, Zachary I. and
         {Azalee Bostroem}, K. and {Burke}, D.~J. and {Casey}, Andrew R. and
         {Crawford}, Steven M. and {Dencheva}, Nadia and {Ely}, Justin and
         {Jenness}, Tim and {Labrie}, Kathleen and {Lim}, Pey Lian and
         {Pierfederici}, Francesco and {Pontzen}, Andrew and {Ptak}, Andy and
         {Refsdal}, Brian and {Servillat}, Mathieu and {Streicher}, Ole},
        title = "{Astropy: A community Python package for astronomy}",
      journal = {\aap},
         year = "2013",
        month = "Oct",
       volume = {558},
          eid = {A33},
        pages = {A33},
          doi = {10.1051/0004-6361/201322068},
archivePrefix = {arXiv},
       eprint = {1307.6212},
 primaryClass = {astro-ph.IM},
       adsurl = {https://ui.adsabs.harvard.edu/abs/2013A&A...558A..33A}
}

@misc{gaiadr4BHsample,
      title={Gaia Data Release 4: Dormant black holes discovered in binaries}, 
      author={{Gaia Collaboration} and T. Mazeh and P. Panuzzo and B. Holl and K. El-Badry and C. Babusiaux and U. Bastian and A. Binnenfeld and L. Eyer and A. Jorissen and S. Shahaf and H. -W. Rix and F. Arenou and D. Bashi and K. Dsilva and N. Leclerc and L. Mahy and A. Mora and O. Orenstein and G. M. Seabroke and Ł. Wyrzykowski and A. G. A. Brown and A. Vallenari and J. Sahlmann and J. H. J. de Bruijne and T. Prusti and J. Bakker and A. Barbier and M. Biermann and O. L. Creevey and C. Ducourant and D. W. Evans and C. Jordi and S. A. Klioner and U. Lammers and L. Lindegren and X. Luri and F. Mignard and S. Randich and P. Sartoretti and R. Smiljanic and P. Tanga and D. Teyssier and N. A. Walton and C. Aerts and C. A. L. Bailer-Jones and M. Cropper and R. Drimmel and A. Hutton and F. Jansen and D. Katz and M. G. Lattanzi and C. Nicolas and C. Soubiran and F. Thévenin and F. van Leeuwen and R. Andrae and M. Audard and R. Blomme and J. Castañeda and F. De Angeli and C. Fabricius and M. Fouesneau and Y. Frémat and L. Galluccio and A. Guerrier and U. Heiter and E. Masana and R. Messineo and K. Nienartowicz and F. Pailler and W. Roux and R. Sordo and G. Gracia-Abril and J. Portell and M. Altmann and K. Benson and J. Berthier and P. W. Burgess and D. Busonero and G. Busso and H. Cánovas and J. M. Carrasco and B. Carry and A. Cellino and N. Cheek and G. Clementini and Y. Damerdji and M. Davidson and P. de Teodoro and L. Delchambre and A. Dell'Oro and E. Fraile Garcia and D. Garabato and P. García-Lario and N. Garralda Torres and P. Gavras and R. Haigron and N. C. Hambly and D. L. Harrison and D. Hatzidimitriou and J. Hernández and S. T. Hodgkin and S. Jamal and G. Jevardat de Fombelle and S. Jordan and A. Krone-Martins and A. C. Lanzafame and A. Lobel and W. Löffler and A. Lorca and O. Marchal and P. M. Marrese and A. Moitinho and P. Montegriffo and K. Muinonen and M. Nuñez Campos and I. Oreshina-Slezak and P. Osborne and E. Pancino and T. Pauwels and A. Recio-Blanco and M. Riello and A. C. Robin and T. Roegiers and L. M. Sarro and C. Siopis and M. Smith and A. Sozzetti and E. Utrilla and K. Weingrill and H. Zhao and U. Abbas and P. Ábrahám and A. Abreu Aramburu and S. Ahmed and V. S. Akhmetov and B. Alessi and D. Almeida and G. Altavilla and M. A. Álvarez and F. Anders and R. I. Anderson and E. Anglada Varela and T. Antoja and S. Baig and D. Baines and S. G. Baker and L. Balaguer-Núñez and Z. Balog and C. Barache and A. Barbieri and M. A. Barstow and S. Bartolomé and J. -L. Bassilana and N. Baudeau and U. Becciani and W. Beordo and M. Bernet and C. Bertolotto and S. Bertone and L. Bianchi and J. Bland-Hawthorn and T. Boch and C. Boeche and F. Boix Duran and A. Bombrun and D. Bossini and S. Bouquillon and J. Braine and L. Bramante and E. Breedt and N. Brouillet and B. Bucciarelli and A. G. Butkevich and R. Buzzi and I. Caballero and D. Cabezas and E. Caffau and R. Cancelliere and T. Cantat-Gaudin and C. Cantero Mitjans and D. Capilla Guilarte and R. Carballo and M. I. Carnerero and L. Casamiquela and A. R. Casey and G. Cassam-Chenaï and M. Castellani and A. Castro-Ginard and V. Cesare and S. Chamarthi and P. Charlot and C. Chaudet and L. Chemin and A. Chiavassa and N. Chornay and D. Chosson and M. Chritin and W. J. Cooper and T. Cornez and A. Couanon and S. Cowell and N. Cristi-Cambiaso and M. Crosta and C. Crowley and M. Cruz Reyes and C. Dafonte and M. Dal Ponte and M. David and P. de Laverny and R. De March and G. De Somma and R. de Souza and A. de Torres and E. F. del Peloso and M. Delbo and A. Delgado and J. -B. Delisle and L. Denglos and T. E. Dharmawardena and F. Di Giacomo and C. Diener and E. Distefano and C. Dolding and I. Dolgakov and H. Enke and J. J. Escribano and P. Esquej and M. Fabrizio and S. Faes and S. Faigler and M. Fatović and G. Fedorets and A. Fernandez Centeno and J. Fernández-Hernández and P. Fernique and A. Fienga and F. Figueras and L. Filipello and C. Fouron and M. Gai and N. Gaillard and M. Galinier and A. Garcia-Serrano and A. Garofalo and E. Gerlach and R. Geyer and P. Giacobbe and G. Gilmore and S. Girona and G. Giuffrida and A. Gomboc and A. Gomez and J. González-Núñez and E. Gosset and M. Granvik and V. Gregori Barrera and B. Grieger and R. Guerra and R. Gutiérrez-Sánchez and J. -L. Halbwachs and S. Harnqvist and M. Haywood and A. Helmi and S. L. Hidalgo and T. Hilger and D. Hobbs and C. Hottier and H. E. Huckle and P. Huijse and J. Hurtado Moreno and M. Illingworth and Ó. Jiménez-Arranz and J. Juaristi Campillo and T. Juhasz and Z. Kaczmarek and I. N. Kallimanis and P. Kervella and S. Khanna and G. Kordopatis and A. J. Korn and Á. Kóspál and Z. Kostrzewa-Rutkowska and K. Kruszyńska and V. Lainey and S. Lambert and A. F. Lanza and C. F. P. Laporte and A. Latorre and J. -F. Le Campion and Y. Lebreton and T. Lebzelter and S. Leccia and I. Lecoeur-Taibi and G. Lecoutre and S. Liao and L. Liberato and E. Licata and T. A. Lister and Z. Liu and J. López-Miralles and C. Loup and M. Madarász and K. Makan and H. Manche and R. Manick and R. G. Mann and M. Manteiga and C. P. Marcellino and J. M. Marchant and M. Marconi and D. Marín Pina and S. Marinoni and D. J. Marshall and J. Martín Lozano and L. Martin Polo and J. M. Martín-Fleitas and G. Marton and C. Mas and D. Mascarenhas and A. Masip and S. Massalkhi and P. J. McMillan and J. Meichsner and J. Merc and S. Messina and Sz. Mészáros and N. R. Millar and A. Mints and D. Mohamed and A. Mohandasan and D. Molina and R. Molinaro and L. Molnár and G. Monari and M. Monguió and A. Montero and L. Monti and S. Moreira and D. Morris and N. Mowlavi and R. Mudimadugula and T. Muraveva and C. Murphy and I. Musella and Z. Nagy and N. Nardetto and C. Navarrete and B. O'Brien and A. Ogden and J. Oliveira and C. Ordenovic and I. Ortiz de Landaluce and C. Pagani and I. Pagano and J. Palacios Calatayud and L. Palaversa and P. A. Palicio and L. Pallas-Quintela and M. Pawlak and S. Payne-Wardenaar and S. Pearson and A. Penttilä and X. Pérez-Couto and S. Perina and J. Phillips and M. Pinamonti and F. -X. Pineau and E. Plachy and G. Plum and E. Poggio and A. Polidoro and D. Pourbaix and A. Prša and L. Pulone and M. Rainer and C. M. Raiteri and P. Ramos and M. Ramos-Lerate and M. Ratajczak and P. Re Fiorentin and C. Reylé and L. Rimoldini and C. Rios Diaz and V. Ripepi and A. Riva and G. Rixon and N. Robichon and C. Robin and M. Romero-Gómez and N. Rowell and D. Ruz Mieres and K. A. Rybicki and G. Sadowski and A. Sáez Núñez and A. Sagristà Sellés and L. Sairam and J. Saiz Santos and V. Sanchez Gimenez and N. Sanna and T. Santana-Ros and M. Sarasso and M. Schölch and M. Schultheis and E. Sciacca and D. Ségransan and M. Semczuk and E. Serpell and A. Siebert and L. Siltala and E. Slezak and R. L. Smart and O. N. Snaith and E. Solano and T. Soler-Terricabras and F. Solitro and D. Souami and F. Spoto and L. A. Squillante and I. A. Steele and H. Steidelmüller and M. Stuhlinger and L. Szabados and M. Szilágyi and F. Taris and M. B. Taylor and R. Teixeira and T. Tepper-Garcia and L. Tolomei and N. Tonello and F. Torra and G. Torralba Elipe and M. Trabucchi and E. Trentin and M. Tsantaki and C. Turon and A. Ulla and N. Unger and M. van Leeuwen and O. Vanel and A. Vecchiato and M. Dirk and D. Vicente and E. Villar and S. Voutsinas and M. Weiler and M. Wicker and A. Yoldas and J. Zorec and S. Zucker and A. Župić},
      year={2026},
      eprint={2612.04279},
      archivePrefix={arXiv},
      primaryClass={astro-ph.SR},
      url={https://arxiv.org/abs/2612.04279}, 
}

@misc{elbadry2026magneticwhitedwarfmerger,
      title={A magnetic white dwarf merger product orbiting the nearest known black hole}, 
      author={Kareem El-Badry},
      year={2026},
      eprint={2612.05617},
      archivePrefix={arXiv},
      primaryClass={astro-ph.SR},
      url={https://arxiv.org/abs/2612.05617}, 
}

@ARTICLE{2002MNRAS.336..449H,
       author = {{Han}, Z. and {Podsiadlowski}, Ph. and {Maxted}, P.~F.~L. and {Marsh}, T.~R. and {Ivanova}, N.},
        title = "{The origin of subdwarf B stars - I. The formation channels}",
      journal = {\mnras},
         year = 2002,
        month = oct,
       volume = {336},
       number = {2},
        pages = {449-466},
          doi = {10.1046/j.1365-8711.2002.05752.x},
archivePrefix = {arXiv},
       eprint = {astro-ph/0206130},
 primaryClass = {astro-ph},
       adsurl = {https://scixplorer.org/abs/2002MNRAS.336..449H}
}

@ARTICLE{2003MNRAS.341..385P,
       author = {{Podsiadlowski}, Ph. and {Rappaport}, S. and {Han}, Z.},
        title = "{On the formation and evolution of black hole binaries}",
      journal = {\mnras},
         year = 2003,
        month = may,
       volume = {341},
       number = {2},
        pages = {385-404},
          doi = {10.1046/j.1365-8711.2003.06464.x},
archivePrefix = {arXiv},
       eprint = {astro-ph/0207153},
 primaryClass = {astro-ph},
       adsurl = {https://scixplorer.org/abs/2003MNRAS.341..385P}
}

@ARTICLE{2017NewAR..78....1M,
       author = {{Mirabel}, F{\'e}lix},
        title = "{The formation of stellar black holes}",
      journal = {\nar},
         year = 2017,
        month = aug,
       volume = {78},
        pages = {1-15},
          doi = {10.1016/j.newar.2017.04.002},
       adsurl = {https://scixplorer.org/abs/2017NewAR..78....1M}
}

@ARTICLE{2006ARA&A..44...49R,
       author = {{Remillard}, Ronald A. and {McClintock}, Jeffrey E.},
        title = "{X-Ray Properties of Black-Hole Binaries}",
      journal = {\araa},
         year = 2006,
        month = sep,
       volume = {44},
       number = {1},
        pages = {49-92},
          doi = {10.1146/annurev.astro.44.051905.092532},
archivePrefix = {arXiv},
       eprint = {astro-ph/0606352},
 primaryClass = {astro-ph},
       adsurl = {https://scixplorer.org/abs/2006ARA&A..44...49R}
}

@ARTICLE{2016A&A...587A..61C,
       author = {{Corral-Santana}, J.~M. and {Casares}, J. and {Mu{\~n}oz-Darias}, T. and {Bauer}, F.~E. and {Mart{\'\i}nez-Pais}, I.~G. and {Russell}, D.~M.},
        title = "{BlackCAT: A catalogue of stellar-mass black holes in X-ray transients}",
      journal = {\aap},
         year = 2016,
        month = mar,
       volume = {587},
          eid = {A61},
        pages = {A61},
          doi = {10.1051/0004-6361/201527130},
archivePrefix = {arXiv},
       eprint = {1510.08869},
 primaryClass = {astro-ph.HE},
       adsurl = {https://scixplorer.org/abs/2016A&A...587A..61C}
}

@ARTICLE{2018MNRAS.475L..15G,
       author = {{Giesers}, Benjamin and {Dreizler}, Stefan and {Husser}, Tim-Oliver and {Kamann}, Sebastian and {Anglada Escud{\'e}}, Guillem and {Brinchmann}, Jarle and {Carollo}, C. Marcella and {Roth}, Martin M. and {Weilbacher}, Peter M. and {Wisotzki}, Lutz},
        title = "{A detached stellar-mass black hole candidate in the globular cluster NGC 3201}",
      journal = {\mnras},
         year = 2018,
        month = mar,
       volume = {475},
       number = {1},
        pages = {L15-L19},
          doi = {10.1093/mnrasl/slx203},
archivePrefix = {arXiv},
       eprint = {1801.05642},
 primaryClass = {astro-ph.SR},
       adsurl = {https://scixplorer.org/abs/2018MNRAS.475L..15G}
}

@ARTICLE{2022NatAs...6.1085S,
       author = {{Shenar}, Tomer and {Sana}, Hugues and {Mahy}, Laurent and {El-Badry}, Kareem and {Marchant}, Pablo and {Langer}, Norbert and {Hawcroft}, Calum and {Fabry}, Matthias and {Sen}, Koushik and {Almeida}, Leonardo A. and et al.},
        title = "{An X-ray-quiet black hole born with a negligible kick in a massive binary within the Large Magellanic Cloud}",
      journal = {Nature Astronomy},
         year = 2022,
        month = jul,
       volume = {6},
        pages = {1085-1092},
          doi = {10.1038/s41550-022-01730-y},
archivePrefix = {arXiv},
       eprint = {2207.07675},
 primaryClass = {astro-ph.HE},
       adsurl = {https://scixplorer.org/abs/2022NatAs...6.1085S}
}

@ARTICLE{2022ApJ...933...83S,
       author = {{Sahu}, Kailash C. and {Anderson}, Jay and {Casertano}, Stefano and {Bond}, Howard E. and {Udalski}, Andrzej and {Dominik}, Martin and {Calamida}, Annalisa and {Bellini}, Andrea and {Brown}, Thomas M. and {Rejkuba}, Marina and et al.},
        title = "{An Isolated Stellar-mass Black Hole Detected through Astrometric Microlensing}",
      journal = {\apj},
         year = 2022,
        month = jul,
       volume = {933},
       number = {1},
          eid = {83},
        pages = {83},
          doi = {10.3847/1538-4357/ac739e},
archivePrefix = {arXiv},
       eprint = {2201.13296},
 primaryClass = {astro-ph.SR},
       adsurl = {https://scixplorer.org/abs/2022ApJ...933...83S}
}

@ARTICLE{2017MNRAS.470.2611M,
       author = {{Mashian}, Natalie and {Loeb}, Abraham},
        title = "{Hunting black holes with Gaia}",
      journal = {\mnras},
         year = 2017,
        month = sep,
       volume = {470},
       number = {3},
        pages = {2611-2616},
          doi = {10.1093/mnras/stx1410},
archivePrefix = {arXiv},
       eprint = {1704.03455},
 primaryClass = {astro-ph.HE},
       adsurl = {https://scixplorer.org/abs/2017MNRAS.470.2611M}
}

@ARTICLE{2022ApJ...931..107C,
       author = {{Chawla}, Chirag and {Chatterjee}, Sourav and {Breivik}, Katelyn and {Moorthy}, Chaithanya Krishna and {Andrews}, Jeff J. and {Sanderson}, Robyn E.},
        title = "{Gaia May Detect Hundreds of Well-characterized Stellar Black Holes}",
      journal = {\apj},
         year = 2022,
        month = jun,
       volume = {931},
       number = {2},
          eid = {107},
        pages = {107},
          doi = {10.3847/1538-4357/ac60a5},
archivePrefix = {arXiv},
       eprint = {2110.05979},
 primaryClass = {astro-ph.GA},
       adsurl = {https://scixplorer.org/abs/2022ApJ...931..107C}
}

@ARTICLE{2023MNRAS.521.4323E,
       author = {{El-Badry}, Kareem and {Rix}, Hans-Walter and {Cendes}, Yvette and {Rodriguez}, Antonio C. and {Conroy}, Charlie and {Quataert}, Eliot and {Hawkins}, Keith and {Zari}, Eleonora and {Hobson}, Melissa and {Breivik}, Katelyn and et al.},
        title = "{A red giant orbiting a black hole}",
      journal = {\mnras},
         year = 2023,
        month = may,
       volume = {521},
       number = {3},
        pages = {4323-4348},
          doi = {10.1093/mnras/stad799},
archivePrefix = {arXiv},
       eprint = {2302.07880},
 primaryClass = {astro-ph.SR},
       adsurl = {https://scixplorer.org/abs/2023MNRAS.521.4323E}
}

@ARTICLE{2023MNRAS.518.1057E,
       author = {{El-Badry}, Kareem and {Rix}, Hans-Walter and {Quataert}, Eliot and {Howard}, Andrew W. and {Isaacson}, Howard and {Fuller}, Jim and {Hawkins}, Keith and {Breivik}, Katelyn and {Wong}, Kaze W.~K. and {Rodriguez}, Antonio C. and et al.},
        title = "{A Sun-like star orbiting a black hole}",
      journal = {\mnras},
         year = 2023,
        month = jan,
       volume = {518},
       number = {1},
        pages = {1057-1085},
          doi = {10.1093/mnras/stac3140},
archivePrefix = {arXiv},
       eprint = {2209.06833},
 primaryClass = {astro-ph.SR},
       adsurl = {https://scixplorer.org/abs/2023MNRAS.518.1057E}
}

@ARTICLE{2024A&A...686L...2G,
       author = {{Gaia Collaboration} and {Panuzzo}, P. and {Mazeh}, T. and {Arenou}, F. and {Holl}, B. and {Caffau}, E. and {Jorissen}, A. and {Babusiaux}, C. and {Gavras}, P. and {Sahlmann}, J. and et al.},
        title = "{Discovery of a dormant 33 solar-mass black hole in pre-release Gaia astrometry}",
      journal = {\aap},
         year = 2024,
        month = jun,
       volume = {686},
          eid = {L2},
        pages = {L2},
          doi = {10.1051/0004-6361/202449763},
archivePrefix = {arXiv},
       eprint = {2404.10486},
 primaryClass = {astro-ph.GA},
       adsurl = {https://scixplorer.org/abs/2024A&A...686L...2G}
}

@ARTICLE{2024MNRAS.529.3729S,
       author = {{Shahaf}, S. and {Hallakoun}, N. and {Mazeh}, T. and {Ben-Ami}, S. and {Rekhi}, P. and {El-Badry}, K. and {Toonen}, S.},
        title = "{Triage of the Gaia DR3 astrometric orbits. II. A census of white dwarfs}",
      journal = {\mnras},
         year = 2024,
        month = apr,
       volume = {529},
       number = {4},
        pages = {3729-3743},
          doi = {10.1093/mnras/stae773},
archivePrefix = {arXiv},
       eprint = {2309.15143},
 primaryClass = {astro-ph.SR},
       adsurl = {https://scixplorer.org/abs/2024MNRAS.529.3729S}
}

@ARTICLE{2024OJAp....7E..58E,
       author = {{El-Badry}, Kareem and {Rix}, Hans-Walter and {Latham}, David W. and {Shahaf}, Sahar and {Mazeh}, Tsevi and {Bieryla}, Allyson and {Buchhave}, Lars A. and {Andrae}, Ren{\'e} and {Yamaguchi}, Natsuko and {Isaacson}, Howard and et al.},
        title = "{A population of neutron star candidates in wide orbits from Gaia astrometry}",
      journal = {The Open Journal of Astrophysics},
         year = 2024,
        month = jul,
       volume = {7},
          eid = {58},
        pages = {58},
          doi = {10.33232/001c.121261},
archivePrefix = {arXiv},
       eprint = {2405.00089},
 primaryClass = {astro-ph.SR},
       adsurl = {https://scixplorer.org/abs/2024OJAp....7E..58E}
}

@ARTICLE{2024NatAs...8.1583W,
       author = {{Wang}, Song and {Zhao}, Xinlin and {Feng}, Fabo and {Ge}, Hongwei and {Shao}, Yong and {Cui}, Yingzhen and {Gao}, Shijie and {Zhang}, Lifu and {Wang}, Pei and {Li}, Xue and et al.},
        title = "{A potential mass-gap black hole in a wide binary with a circular orbit}",
      journal = {Nature Astronomy},
         year = 2024,
        month = dec,
       volume = {8},
        pages = {1583-1591},
          doi = {10.1038/s41550-024-02359-9},
archivePrefix = {arXiv},
       eprint = {2409.06352},
 primaryClass = {astro-ph.SR},
       adsurl = {https://scixplorer.org/abs/2024NatAs...8.1583W}
}

@ARTICLE{2026ApJ..1010..216Z,
       author = {{Zhou}, Junxing and {Gu}, Wei-Min},
        title = "{A Sample of Long-period Binaries with Dormant Compact-object Candidates from LAMOST DR13 MRS and Gaia DR3}",
      journal = {\apj},
         year = 2026,
        month = oct,
       volume = {1010},
       number = {2},
          eid = {216},
        pages = {216},
          doi = {10.3847/1538-4357/aeaa3a},
archivePrefix = {arXiv},
       eprint = {2609.30764},
 primaryClass = {astro-ph.SR},
       adsurl = {https://scixplorer.org/abs/2026ApJ..1010..216Z}
}

@ARTICLE{2026arXiv261114998Z,
       author = {{Zhao}, Xinlin and {Wang}, Song and {Xiao}, Guang-Yao and {Sun}, Meng and {Soria}, Roberto and {Akira Rocha}, Kyle and {Goggage}, Seth and {Wang}, Pengfei and {Yan}, Hongliang and {Mao}, Xuan and et al.},
        title = "{Discovery of a likely supermassive neutron star in a remarkably wide binary}",
      journal = {arXiv e-prints},
         year = 2026,
        month = nov,
          eid = {arXiv:2611.14998},
        pages = {arXiv:2611.14998},
          doi = {10.48550/arXiv.2611.14998},
archivePrefix = {arXiv},
       eprint = {2611.14998},
 primaryClass = {astro-ph.HE},
       adsurl = {https://scixplorer.org/abs/2026arXiv261114998Z}
}

@misc{gaiadr4astrometricbinary,
      title={Gaia DR4: Astrometric Binary Processing}, 
      author={F. Arenou and P. Panuzzo and N. Leclerc and J. -L. Halbwachs and S. Faes and W. Roux and U. Bastian and P. Gavras and H. Steidelmüller and S. Klioner and E. Gerlach and R. Geyer and J. Hernández and M. Ramos-Lerate and C. Babusiaux and J. -B. Delisle and B. Holl and J. Sahlmann and D. Ségransan and Y. Damerdji and N. Bauchet and G. Cassam-Chenaï and D. Teyssier and A. Barbier and D. Mohamed and A. Polidoro and D. Pourbaix},
      year={2026},
      eprint={2612.04623},
      archivePrefix={arXiv},
      primaryClass={astro-ph.SR},
      url={https://arxiv.org/abs/2612.04623}, 
}

@ARTICLE{1975A&A....42..407G,
       author = {{Gustafsson}, B. and {Bell}, R.~A. and {Eriksson}, K. and {Nordlund}, A.},
        title = "{A grid of model atmospheres for metal-deficient giant stars. I.}",
      journal = {\aap},
         year = 1975,
        month = sep,
       volume = {42},
        pages = {407-432},
       adsurl = {https://ui.adsabs.harvard.edu/abs/1975A&A....42..407G}
}

@ARTICLE{2008A&A...486..951G,
       author = {{Gustafsson}, B. and {Edvardsson}, B. and {Eriksson}, K. and {J{\o}rgensen}, U.~G. and {Nordlund}, {\r{A}}. and {Plez}, B.},
        title = "{A grid of MARCS model atmospheres for late-type stars. I. Methods and general properties}",
      journal = {\aap},
         year = 2008,
        month = aug,
       volume = {486},
       number = {3},
        pages = {951-970},
          doi = {10.1051/0004-6361:200809724},
archivePrefix = {arXiv},
       eprint = {0805.0554},
 primaryClass = {astro-ph},
       adsurl = {https://ui.adsabs.harvard.edu/abs/2008A&A...486..951G}
}

@ARTICLE{2017AJ....153..234B,
       author = {{Bohlin}, Ralph C. and {M{\'e}sz{\'a}ros}, Szabolcs and {Fleming}, Scott W. and {Gordon}, Karl D. and {Koekemoer}, Anton M. and {Kov{\'a}cs}, J{\'o}zsef},
        title = "{A New Stellar Atmosphere Grid and Comparisons with HST/STIS CALSPEC Flux Distributions}",
      journal = {\aj},
         year = 2017,
        month = may,
       volume = {153},
       number = {5},
          eid = {234},
        pages = {234},
          doi = {10.3847/1538-3881/aa6ba9},
archivePrefix = {arXiv},
       eprint = {1704.00653},
 primaryClass = {astro-ph.SR},
       adsurl = {https://scixplorer.org/abs/2017AJ....153..234B}
}

@ARTICLE{2011CSE....13b..22V,
       author = {{Van Der Walt}, St{\'e}fan and {Colbert}, S. Chris and {Varoquaux}, Ga{\"e}l},
        title = "{The NumPy Array: A Structure for Efficient Numerical Computation}",
      journal = {Computing in Science and Engineering},
         year = 2011,
        month = mar,
       volume = {13},
       number = {2},
        pages = {22-30},
          doi = {10.1109/MCSE.2011.37},
archivePrefix = {arXiv},
       eprint = {1102.1523},
 primaryClass = {cs.MS},
       adsurl = {https://ui.adsabs.harvard.edu/abs/2011CSE....13b..22V}
}
\bibliographystyle{aasjournalv7}

\end{document}